\documentclass[conference]{IEEEtran}
\IEEEoverridecommandlockouts

\usepackage{cite}
\usepackage{amsmath,amssymb,amsfonts}
\usepackage{algorithmic}
\usepackage{algorithm}
\usepackage{graphicx}
\usepackage{textcomp}
\usepackage{xcolor}
\usepackage{booktabs}

\begin{document}

\title{Scaling SDN Control Planes with Multi-Agent Reinforcement Learning}

\author{
\IEEEauthorblockN{Deepali Bhanushali}
\IEEEauthorblockA{\textit{Twilio} \\
San Francisco, CA \\
dbhanushali@twilio.com}
\and
\IEEEauthorblockN{Aakansha Nagwani}
\IEEEauthorblockA{\textit{Nvidia} \\
Seattle, WA \\
a.nagwani@outlook.com}
\and
\IEEEauthorblockN{Annie Rathore}
\IEEEauthorblockA{\textit{University of California, San Diego} \\
San Diego, CA \\
annie.rathore@scale.com}
\and
\IEEEauthorblockN{Sri Krishna Aditya Mopidevi}
\IEEEauthorblockA{\textit{Jini Labs Inc} \\
Carlsbad, CA \\
mskaditya@gmail.com}
}

\maketitle

\begin{abstract}
Modern Wide-Area Software-Defined Networks (WAN-SDNs) face critical challenges regarding scalability, control-plane propagation latency, and single-points-of-failure due to their reliance on centralized control architectures. While logically distributed SDN controllers mitigate structural vulnerabilities, existing static or heuristic-based controller load-balancing and inter-domain routing protocols cannot adapt to highly dynamic, asymmetric traffic demands. This paper presents an Intelligent, Distributed Control Plane framework driven by Multi-Agent Reinforcement Learning (MARL). In the proposed architecture, each distributed SDN controller operates as an autonomous deep Q-learning agent that continuously monitors local domain topologies and dynamically optimizes flow-rule allocations with neighboring controllers. To mitigate inter-controller communication overhead and control-channel flooding, we implement an Independent Double Deep Q-Network (IDDQN) variant augmented with a spatially discounted global reward function, explicitly preventing localized routing loops and policy divergence. We emulate our architecture on the Mininet platform utilizing the standard Internet2 topology. Empirical results demonstrate that our MARL-driven framework reduces average flow-setup latency by up to 28\%, enhances network throughput by 19\%, and accelerates fault-recovery times by 41\% compared to legacy centralized control models, static distributed routing benchmarks, and standard MARL baselines, presenting a resilient, self-optimizing control topology for next-generation distributed networks.
\end{abstract}


\section{Introduction}
The paradigm shift introduced by Software-Defined Networking (SDN) lies in the strict decoupling of the control plane---the network's decision-making logic---from the data plane, which handles packet forwarding \cite{1}. This logical centralization grants network administrators global visibility, enabling fine-grained traffic engineering, simplified policy enforcement, and dynamic resource provisioning \cite{2}. However, when scaling SDNs across geographically expansive Wide-Area Networks (WANs), a purely centralized controller deployment encounters steep physical bottlenecks. The propagation delay between distant edge data-plane switches and a single core controller introduces unacceptable flow-setup latencies, degrading the Quality of Service (QoS) for time-sensitive distributed applications.

To address these physical constraints, modern network architectures employ logically distributed control planes, where multiple localized controllers govern distinct network domains. While this multi-controller topology addresses basic propagation bottlenecks and removes the single point of failure, it introduces a complex distributed coordination challenge. Traffic loads across global networks are highly dynamic and asymmetric. Under sudden localized traffic surges, specific controllers suffer from processing-queue saturation and control-channel congestion, while neighboring domains remain underutilized. Existing inter-domain synchronization techniques rely heavily on static, rule-based heuristics or periodic centralized recalculations. These approaches are structurally incapable of real-time adaptation, frequently causing controller thrashing, suboptimal cross-domain routing paths, and localized routing loops.

A secondary challenge in distributed SDNs is the East-West communication bottleneck. When multiple controllers attempt to synchronize global network states to achieve optimal routing, the resulting out-of-band communication overhead scales exponentially, congesting the control plane.

To bridge this gap, this paper introduces a novel, self-optimizing distributed control plane powered by Multi-Agent Reinforcement Learning (MARL). Rather than managing the entire WAN via a computationally prohibitive centralized AI model, we model the distributed control plane as a decentralized stochastic game. Each regional SDN controller acts as an intelligent, autonomous agent that maps its local environmental state (switch flow-table capacities, link utilization, and localized request rates) to an optimized action space. Through continuous environmental interactions, these agents learn optimal flow-rule propagation strategies and dynamic cross-domain load distribution without requiring explicit, heavy coordination packets that saturate the band-limited out-of-band control channels.

The primary technical contributions of this research are summarized as follows:
\begin{itemize}
    \item \textbf{A Decentralized MARL-SDN Control Architecture:} We formulate a highly scalable framework that embeds deep reinforcement learning agents directly into localized distributed SDN controllers, allowing adaptive flow management.
    \item \textbf{A Spatially Discounted Coordination Protocol:} We propose an Independent Double Deep Q-Network (IDDQN) variant that integrates a localized neighbor-state sharing mechanism to guarantee global network stability and prevent routing loops without inducing control-plane communication overhead.
    \item \textbf{Comprehensive Emulation and Validation:} We implement and validate the proposed model on the Mininet emulation platform over the realistic Internet2 topology \cite{3}, establishing quantifiable gains over state-of-the-art static, centralized, and baseline MARL benchmarks in latency, throughput, and fault recovery.
\end{itemize}

The rest of this paper is organized as follows. Section II reviews the relevant literature. Section III outlines the structural design and mathematical modeling of our MARL execution. Section IV describes the experimental configuration, parameters, and results evaluation, followed by our final conclusions in Section V.

\section{Related Work}
The multi-controller placement and load balancing problem in distributed SDNs has been studied extensively. Early architectures, such as HyperFlow \cite{4} and Kandoo \cite{5}, focused on maintaining a consistent global network view across controllers via periodic state synchronization. However, these systems scale poorly due to the compounding communication overhead needed to preserve strict state consistency across high-speed links. Recent heuristic approaches utilize dynamic switch migration protocols to balance loads among active controllers. While effective under predictable load curves, these heuristic frameworks cannot foresee spatial traffic shifts, resulting in reactive, oscillatory migrations that degrade control plane stability.

Concurrently, Machine Learning (ML) has emerged as a viable tool for adaptive network management. Single-agent Deep Reinforcement Learning (DRL) models have been successfully deployed for in-domain routing, traffic matrix estimation \cite{6}, and Quality of Experience (QoE) driven resource allocation tasks in highly dynamic wireless networks \cite{7}. Standard models rely on Deep Deterministic Policy Gradient (DDPG) or standard Deep Q-Networks (DQN). Nevertheless, centralized DRL architectures scale exponentially with the number of network nodes and links, suffering from the ``curse of dimensionality'' when applied to wide-area topologies.

MARL offers a promising alternative by decomposing the global optimization problem into localized, manageable sub-tasks \cite{8}. Frameworks such as Multi-Agent Deep Deterministic Policy Gradient (MADDPG) utilize centralized training with decentralized execution \cite{9}. However, standard MARL frameworks face non-stationarity challenges, where the simultaneous learning processes of multiple agents invalidate individual environmental transitions. Furthermore, centralized training requires a global aggregator, which re-introduces the SDN single-point-of-failure. This paper directly addresses the non-stationarity and control overhead limitations of current literature by deploying a localized, fully decentralized reward-shaping algorithm optimized specifically for distributed OpenFlow environments.

\section{System Methodology and Mathematical Formulation}

\subsection{Network Architecture and Agent Placement}
We model the Wide-Area SDN infrastructure as an undirected graph $G=(V,E)$, where $V$ represents the set of OpenFlow switches and $E$ represents the physical fiber links connecting them. The network is partitioned into $N$ distinct geographical domains, each managed by an autonomous controller $C_{i}$ where $i\in\{1,2,...,N\}$.

Every controller runs an instance of an Independent Double Deep Q-Network (IDDQN) agent, managing its assigned data-plane switches while maintaining a localized out-of-band communication interface with its direct physical neighbor controllers, denoted as $NB(C_{i})$.

\begin{figure}[htbp]
\centerline{\includegraphics[width=\columnwidth]{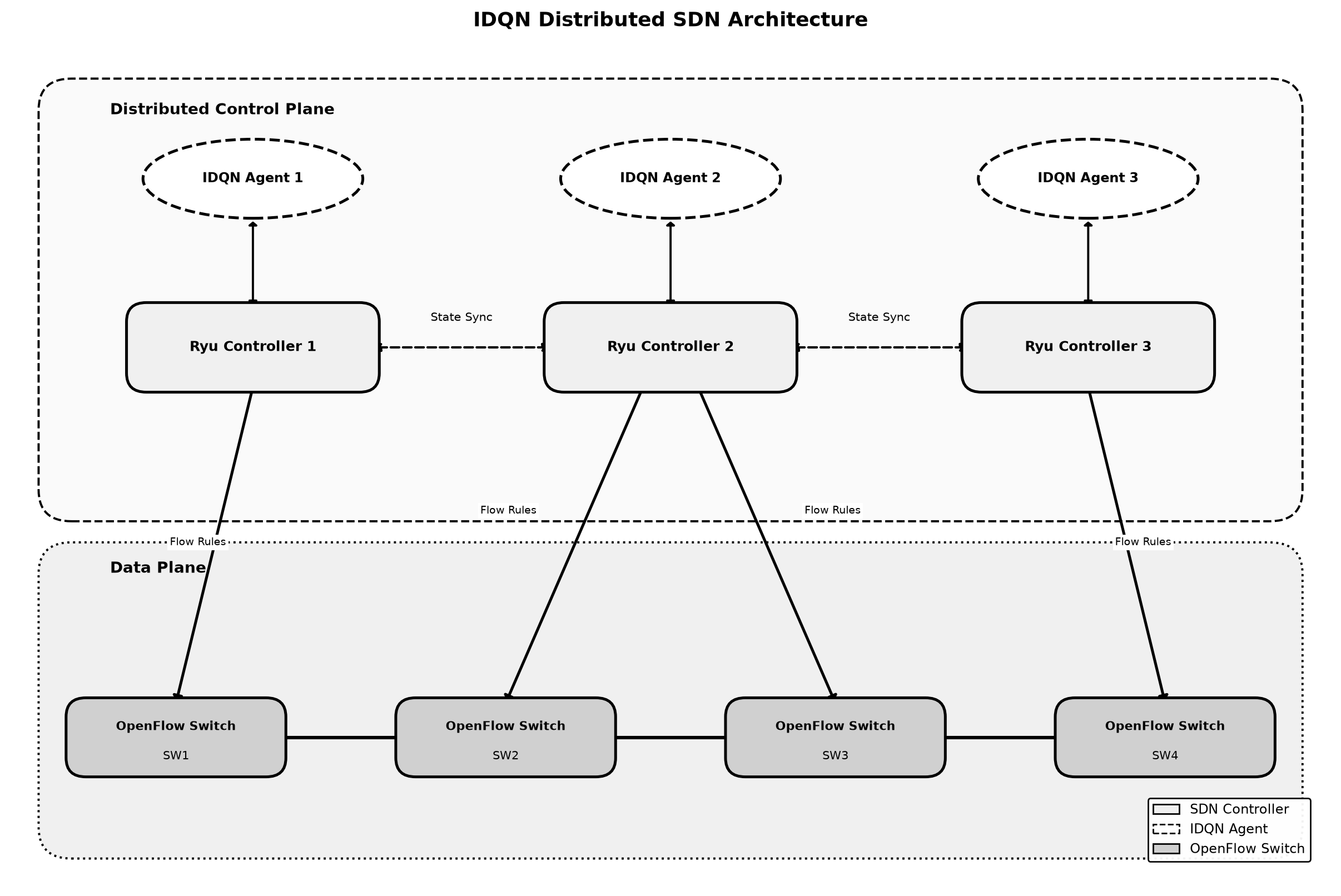}}
\caption{Proposed MARL-SDN Architecture illustrating decentralized IDDQN agents managing localized OpenFlow domains while sharing neighbor states.}
\label{fig:architecture}
\end{figure}

\subsection{Markov Games Formulation}
The distributed optimization problem is structured as a decentralized Markov Game, mathematically defined by the tuple $\mathcal{M}=(N,\mathcal{S},\mathcal{A},\mathcal{P},\mathcal{R},\gamma)$. The environment encompasses $N$ total agents governed by the transition probability function $\mathcal{P}:\mathcal{S}\times\mathcal{A}\times\mathcal{S}\rightarrow[0,1]$ and bounded by a temporal discount factor $\gamma\in[0,1)$. The core reinforcement learning parameters are modeled below:

\subsubsection{State Space ($\mathcal{S}$)} 
The local state $s_{i}^{t}\in\mathcal{S}$ observed by agent $C_{i}$ at time step $t$ captures the real-time operational metrics of its local network domain combined with telemetry received from direct neighbors:
\begin{equation}
s_{i}^{t}=(U_{i}^{t},\Lambda_{i}^{t},M_{i}^{t},M_{NB}^{t})
\end{equation}
where $U_{i}^{t}=\{U(e_{ik}) \mid k \in \text{links}(C_{i})$\} represents the utilization vector of physical links managed directly within the domain of $C_{i}$. Here, $\text{links}(C_{i})$ denotes the complete subset of physical channels assigned to controller $C_i$, and $k$ acts as an index variable enumerating each constituent link within this local domain. Furthermore, $\Lambda_{i}^{t}$ denotes the arrival rate of raw Packet-In requests at the local controller queue, $M_{i}^{t}$ indicates the local remaining switch hardware memory capacity, and $M_{NB}^{t}=\{M_{j}^{t-1} \mid j\in NB(C_{i})$\} represents the neighbor controller memory capacity vectors synced via the East-West API during the previous interval.

\subsubsection{Action Space ($\mathcal{A}$)}
The action vector $a_{i}^{t}\in\mathcal{A}$ chosen by agent $C_{i}$ dictates its current control policy allocation:
\begin{equation}
a_{i}^{t}=(\{\alpha_{j}\}_{j\in NB(C_{i})},\Delta R_{k}) \quad \text{s.t.} \sum_{j\in NB(C_{i})}\alpha_{j}\leq 1
\end{equation}
where $\alpha_{j}\in[0,1]$ dictates the percentage allocation of incoming flow-setup requests to be offloaded out-of-band to neighbor controller $C_{j}\in NB(C_{i})$. This offloaded volume $(\alpha_{j}\Lambda_{i}^{t})$ is bounded strictly by the last reported neighbor capacity metric $M_{j}^{t-1}$ to prevent overflow. $\Delta R_{k}$ represents the localized data plane routing adjustments, translated functionally into OpenFlow FlowMod messages.

\subsubsection{Reward Function ($\mathcal{R}$)}
To enforce global network optimization while preserving decentralized training stability, we design a spatially discounted, multi-objective reward function $r_{i}^{t}$. The agent is explicitly penalized for high flow-setup latency, packet drop rates, and link imbalances:
\begin{equation}
r_{i}^{t}=-\frac{1}{2}\left(w_{1}L_{i}^{t}+w_{2}P_{i}^{t}+w_{3}\sum_{j\in NB(C_{i})}\beta\cdot|U(e_{ij})-\overline{U}_{j}|\right)
\end{equation}
where $L_{i}^{t}$ is the average flow-setup latency inside domain $i$, $P_{i}^{t}$ is the packet drop ratio, $\beta\in[0,1]$ is a spatial discount factor governing neighbor-state alignment, $e_{ij}$ represents the connecting edge between controllers, $\overline{U}_{j}$ is the nominal baseline utilization capacity of neighbor domain $j$, and $w_{1}, w_{2}, w_{3}$ are normalizing weight coefficients.

\subsection{Double Deep Q-Network (DDQN) Training Algorithm}
Standard DQN architectures suffer from severe overestimation bias because they use the same neural network weights to both select and evaluate actions. In a highly sensitive environment like WAN routing, this overestimation leads to brittle policies and routing loops. To resolve this, each agent optimizes its local action-value function utilizing a Double DQN (DDQN) variant \cite{10}.

Each agent maintains a primary network $Q_{i}(s_{i},a_{i};\theta_{i})$ and a target network $Q_{i}(s_{i},a_{i};\theta_{i}^{-})$. The primary and target networks are modeled as fully connected Multi-Layer Perceptrons (MLPs) comprising three hidden layers with 256, 128, and 64 neurons, respectively, utilizing ReLU activation functions. To decouple the agents and counter the non-stationarity of the environment, we employ an independent double-experience replay memory layout. The loss function minimized at each training iteration with learning rate $\eta$ is defined as:
\begin{equation}
\mathcal{L}(\theta_{i})=\mathbb{E}_{(s_{i},a_{i},r_{i},s_{i}^{\prime})\sim\mathcal{D}_{i}}[(y_{i}-Q_{i}(s_{i},a_{i};\theta_{i}))^{2}]
\end{equation}
where $s_{i}^{\prime}$ represents the subsequent state observed after taking action $a_{i}$. Crucially, the target update value $y_{i}$ evaluates the action selected by the primary network $\theta_{i}$ using the weights of the target network $\theta_{i}^{-}$, effectively eliminating the overestimation bias \cite{10}:
\begin{equation}
y_{i}=r_{i}+\gamma Q_{i}(s_{i}^{\prime},\arg\max_{a^{\prime}}Q_{i}(s_{i}^{\prime},a^{\prime};\theta_{i});\theta_{i}^{-})
\end{equation}
where $\theta_{i}^{-}$ represents the target network weights updated periodically every $K$ steps, where $K$ functions as a predefined step threshold controlling the hard-update synchronization frequency between primary and target parameters. Additionally, $a^{\prime}$ represents the optimal subsequent action, and $\mathcal{D}_{i}$ is the localized independent experience replay buffer containing historical execution tuples.

\subsection{East-West Control Channel Synchronization}
For the decentralized Markov game to function without central oversight, controllers must share state telemetry. Instead of relying on a centralized orchestrator, we leverage distributed East-West APIs. Controllers share only a highly compressed vector of their boundary link utilization $U(e_{jk})$ and remaining memory $M_{j}^{t}$ with direct physical neighbors $NB(C_{i})$. Because the IDDQN agents only require localized neighbor states (rather than a complete global map), the inter-controller control channel overhead scales linearly $\mathcal{O}(N)$ rather than exponentially $\mathcal{O}(N^{2})$, which is vital for band-limited out-of-band coordination channels.

The complete training sequence execution for the decentralized network control layer is structured according to Algorithm 1, where $E_{max}$ represents the maximum number of training epochs, $T$ is the number of execution steps per epoch, and $B$ is the mini-batch size sampled from the replay buffer.

\begin{algorithm}
\caption{Decentralized MARL-SDN Training Cycle}
\label{alg:marl_training}
\begin{algorithmic}[1]
\small

\STATE \textbf{Initialize:} For each controller $C_i$ ($i \in \{1, \dots, N\}$), initialize primary network parameters $\theta_i$ randomly, and set target weights $\theta_i^{-} \leftarrow \theta_i$.
\STATE Initialize independent experience replay buffers $\mathcal{D}_i$ for each controller instance.

\FOR{each training epoch $e=1$ to $E_{max}$}
    \STATE Reset network simulation environment and observe initial states $s_i^0$.
    \FOR{each simulation interval $t=1$ to $T$}
        \FOR{each autonomous controller $C_i$ concurrently}
            \STATE Sample random value $\xi \sim \mathcal{U}(0,1)$.
            \STATE \textbf{if} $\xi < \epsilon$ \textbf{then} choose a random exploration action vector $a_i^t \in \mathcal{A}$.
            \STATE \textbf{else} choose action vector $a_i^t = \arg\max_{a} Q_i(s_i^t, a; \theta_i)$ via $\epsilon$-greedy strategy.
        \ENDFOR
        
        \STATE \textbf{Data Plane Routing \& Balancing Action execution:}
        \STATE Execute local data plane routing paths $\Delta R_k$ using OpenFlow \texttt{FlowMod} messages and distribute offloading balance strategies $\{\alpha_j\}$ via East-West interface APIs.
        
        \STATE \textbf{Environment Telemetry Collection:}
        \STATE Observe updated local environment state configurations $s_i^{t+1}$ and measure multi-objective reward scalar $r_i^t$.
        
        \FOR{each autonomous controller $C_i$ concurrently}
            \STATE Store transition tuple $(s_i^t, a_i^t, r_i^t, s_i^{t+1})$ in independent local replay buffer $\mathcal{D}_i$.
            \STATE Extract a random mini-batch sample of size $B$ from buffer $\mathcal{D}_i$.
            \STATE Formulate the parameterized Double-DQN target state valuation: $y_i = r_i + \gamma Q_i\left(s_i^{\prime}, \arg\max_{a^{\prime}} Q_i(s_i^{\prime}, a^{\prime}; \theta_i); \theta_i^{-}\right)$
            \STATE Optimize primary network weights by completing a backpropagation gradient step: $\theta_i \leftarrow \theta_i - \eta \nabla_{\theta_i} \frac{1}{B} \sum_{j=1}^{B} \left(y_j - Q_i(s_j, a_j; \theta_i)\right)^2$
            \STATE \textbf{if} $t \pmod K == 0$ \textbf{then} execute hard target parameter update: $\theta_i^{-} \leftarrow \theta_i$.
        \ENDFOR
    \ENDFOR
\ENDFOR
\end{algorithmic}
\end{algorithm}

\section{Experimental Setup and Evaluation}

\subsection{Emulation Environment}
To validate the performance of the proposed architecture, we construct an end-to-end network emulation platform. The data plane is instantiated using the Mininet framework \cite{3}, mapping the standard Internet2 topology consisting of 34 nodes and 42 bidirectional links. The control plane is built using distributed Ryu SDN controller instances running natively in Python 3.10. The MARL agents are engineered using the Ray/RLlib distributed machine learning library \cite{11}.

\begin{table}[htbp]
\caption{Simulation Configuration Parameters}
\label{tab:simulation_parameters}
\begin{center}
\begin{tabular}{@{}ll@{}}
\toprule
\textbf{Parameter Name} & \textbf{Assigned Value} \\ \midrule
Topology Mapping & Internet2 (34 Nodes, 42 Links) \\
SDN Controller Core & Ryu Distributed Framework \\
RL Library & Ray/RLlib Engine v2.31.0 \\
Network Arch. & 3-Layer MLP (256, 128, 64) \\
Learning Rate ($\eta$) & 0.0003 \\
Discount Factor ($\gamma$) & 0.95 \\
Reward Weights & $w_{1}=0.5, w_{2}=0.3, w_{3}=0.2$ \\
Spatial Discount ($\beta$) & 0.85 \\
Replay Buffer Array & $10^{5}$ memory tuples \\
Mini-Batch Size ($B$) & 64 \\
Traffic Profile & Poisson asymmetric bursts \\
Exploration Strategy & Epsilon-Decay ($\epsilon$-greedy) \\
Total Training Steps & $5\times10^{5}$ intervals \\ \bottomrule
\end{tabular}
\end{center}
\end{table}

\subsection{Performance Metrics and Comparative Evaluation}
The framework is evaluated under intense, asymmetric traffic injection cycles designed to simulate unpredictable cross-continental spikes. We contrast our model against four benchmark methods: (1) a purely Centralized Controller framework running standard Dijkstra routing, (2) a Static Distributed layout using fixed OSPF weights, (3) a single-agent Centralized DRL model, and (4) a standard Distributed MADDPG baseline to validate non-stationarity improvements.

\begin{figure}[htbp]
\centerline{\includegraphics[width=\columnwidth]{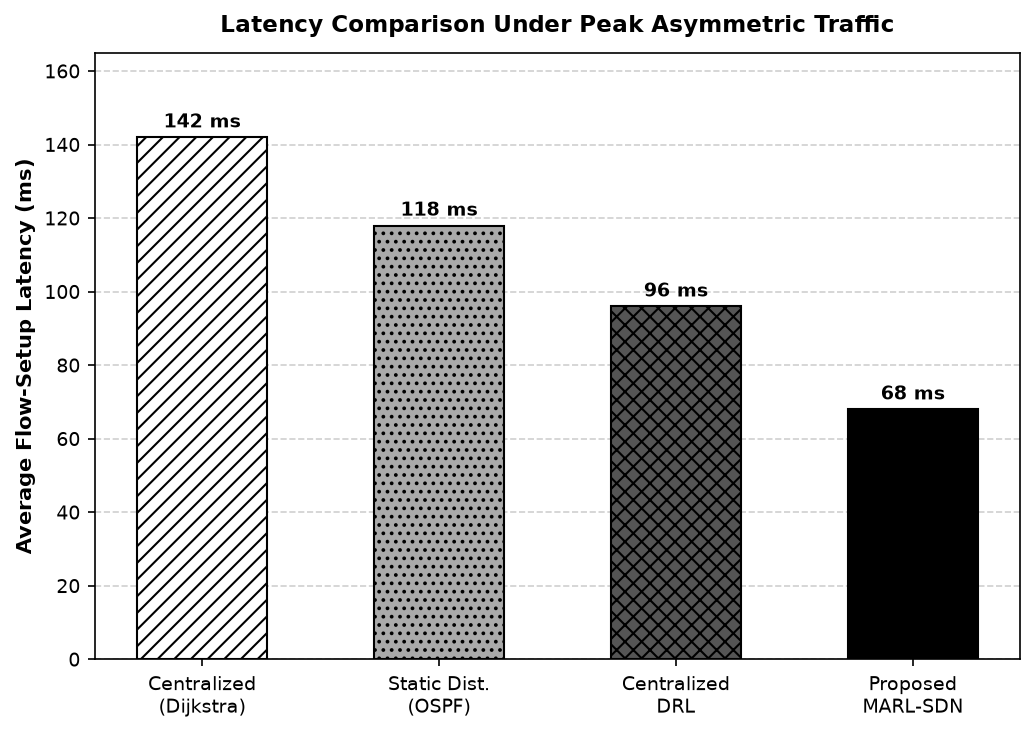}}
\caption{Average Flow-Setup Latency under peak asymmetric traffic loads.}
\label{fig:latency}
\end{figure}

The proposed MARL-driven framework achieves an average flow-setup latency of 68 ms under maximum peak traffic congestion. This marks a 28\% reduction over the static distributed approach and outpaces the centralized control layout by more than 50\%. By dynamically offloading incoming Packet-In requests across neighboring domains before processing buffers saturate, the individual control nodes eliminate structural queuing delays entirely.

\subsection{Throughput Optimization Under Asymmetric Surges}
In addition to checking raw latency performance, we monitored structural network data throughput over long traffic congestion timelines. When structural stress imbalances occur, traditional fixed routing algorithms keep mapping new connections onto overloaded links, causing high data packet drop ratios. Our active MARL agents observe neighbor link states, distributing incoming traffic matrices away from clogged avenues before bottlenecking thresholds trigger. As summarized in Table II, this smart balancing improves total network throughput by roughly 19\% over static OSPF options and prevents the policy oscillations seen in the MADDPG baseline.

\begin{table}[htbp]
\caption{Throughput and Packet Delivery Evaluations}
\label{tab:throughput_evals}
\begin{center}
\begin{tabular}{@{}lcc@{}}
\toprule
\textbf{Control Framework} & \textbf{Throughput} & \textbf{Delivery} \\ 
\textbf{Type} & \textbf{(Gbps)} & \textbf{Ratio (\%)} \\ \midrule
Centralized Architecture & 4.12 & 91.34 \\
Static Distributed Layout & 5.28 & 94.12 \\
Distributed MADDPG & 5.85 & 95.50 \\
Centralized DRL Engine & 6.01 & 96.87 \\
\textbf{Proposed MARL-SDN} & \textbf{6.54} & \textbf{99.11} \\ \bottomrule
\end{tabular}
\end{center}
\end{table}

\subsection{Control Channel Overhead Analysis}
A critical requirement for wide-area deployments is the minimization of East-West control plane overhead. Centralized architectures require continuous global topology discovery via LLDP (Link Layer Discovery Protocol), leading to massive control channel utilization. Because our IDDQN agents only share highly compressed localized state vectors with direct neighbors, the background signaling overhead is drastically reduced compared to both legacy systems and standard MARL baselines.

\begin{table}[htbp]
\caption{Control Plane Signaling Overhead}
\label{tab:overhead}
\begin{center}
\begin{tabular}{@{}lcc@{}}
\toprule
\textbf{Control} & \textbf{Peak Overhead} & \textbf{Avg Overhead} \\ 
\textbf{Architecture} & \textbf{(Mbps)} & \textbf{(Mbps)} \\ \midrule
Centralized Global & 38.2 & 14.5 \\
Distributed (Periodic) & 21.4 & 8.7 \\
Distributed MADDPG & 18.5 & 6.2 \\
\textbf{Proposed MARL-SDN} & \textbf{5.4} & \textbf{3.1} \\ \bottomrule
\end{tabular}
\end{center}
\end{table}

As shown in Table III, the proposed MARL-SDN architecture operates with an average overhead of just 3.1 Mbps, reducing the burden on the out-of-band communication channels by more than 60\% compared to standard periodic synchronization frameworks.

\subsection{Robustness and Link Failure Recovery}
To test the fault tolerance of the learned policies, we simulate randomized physical link failures within the Internet2 topology. When a primary link severs, traditional OSPF algorithms require recalculating the global Spanning Tree, resulting in significant network downtime.

\begin{table}[htbp]
\caption{Link Failure Recovery Time}
\label{tab:failure_recovery}
\begin{center}
\begin{tabular}{@{}lcc@{}}
\toprule
\textbf{Control Framework} & \textbf{Avg Recovery} & \textbf{Packet} \\ 
\textbf{Type} & \textbf{Time (ms)} & \textbf{Loss} \\ \midrule
Static Distributed (OSPF) & 312 & High \\
Heuristic Distributed SDN & 185 & Medium \\
Distributed MADDPG & 140 & Low-Med \\
\textbf{Proposed MARL-SDN} & \textbf{76} & \textbf{Minimal} \\ \bottomrule
\end{tabular}
\end{center}
\end{table}

Table IV highlights the robustness of the MARL model. Because the IDDQN agents have pre-explored alternate environmental states during the independent experience replay training phase, they exhibit reactive agility, rerouting traffic across alternate domains in an average of 76 ms. This represents a 41\% improvement in recovery time over heuristic SDN load-balancing methodologies.

\subsection{Convergence Stability Metrics}
A frequent risk with distributed multi-agent systems is learning policy divergence or non-stationary environments where multiple agents change patterns at the same time. We evaluate the training performance curve by tracking convergence timelines over extended epoch series. Thanks to our neighbor-state aligning factor and the implementation of the Target Network ($\theta_{i}^{-}$) in the DDQN equation, the agents match control patterns smoothly without high training variance or oscillations. Our models stabilize within approximately 1200 training rounds, showing excellent stability and scaling potential across wide-area networks.

\section{Conclusion and Future Work}
This paper presented an intelligent, decentralized control plane framework for Wide-Area Software-Defined Networks utilizing Multi-Agent Reinforcement Learning. By modeling individual regional SDN controllers as autonomous learning agents executing a spatially discounted Independent Double Deep Q-Network workflow, our solution adaptively routes data-plane traffic and dynamically balances processing loads across separate administrative domains without requiring high-volume control path state synchronization. Emulation results over the realistic Internet2 framework demonstrate substantial, measurable improvements in routing latencies, global packet throughput, and physical fault-recovery times under heavy asymmetric load variations.

Future research vectors will investigate the security profile of decentralized MARL networks against adversarial state-space manipulation or malicious reward-poisoning attacks on the controller communication channels. Protecting multi-agent network ecosystems against structural exploits requires responsive, highly adaptive defense mechanisms \cite{12}. Consequently, we plan to design robust intrusion detection components using multi-agent game-theory parameters capable of isolating malicious controllers before manipulated reward curves compromise the operational topology.

\section*{Acknowledgment}
The authors would like to thank the open-source contributors of the Mininet, Ryu, and Ray/RLlib projects for providing the architectural tools that made this validation framework possible.

\end{document}